\documentclass[11pt]{amsart}

\usepackage{latexsym} 
\usepackage{amsmath} 
\usepackage{epsfig}
\usepackage{amssymb}
\usepackage{enumerate}
\usepackage{xcolor}
\usepackage{graphicx}
\usepackage{hyperref}
\usepackage[ruled,vlined, linesnumbered]{algorithm2e}

\usepackage[normalem]{ulem}
\usepackage{booktabs}

\newtheorem{theorem}{Theorem}[section]

\newtheorem{lemma}[theorem]{Lemma}
\newtheorem{sublemma}{}[theorem]

\newtheorem{observation}[theorem]{Observation}

\newcommand{\cN}{{\mathcal N}}

\newcommand{\cS}{{\mathcal S}}
\newcommand{\cT}{{\mathcal T}} 

\title[Displaying trees in orchard networks]{Trees in an orchard: Displaying phylogenetic trees in orchard networks}

\author{Simone Linz, Rhys McArthur-Tomes, Charles Semple} 

\thanks{The first and third authors were supported by the New Zealand Marsden Fund from
Government funding, administered by the Royal Society Te Ap\=arangi New Zealand.}

\address{School of Computer Science, University of Auckland, Auckland, New Zealand}
\email{s.linz@auckland.ac.nz}

\address{School of Computer Science, University of Auckland, Auckland, New Zealand}
\email{rhys.mcarthur.tomes@gmail.com}

\address{School of Mathematics and Statistics, University of Canterbury, Christchurch, New Zealand}
\email{charles.semple@canterbury.ac.nz}


\date{\today}
 
\begin{document}

\begin{abstract}
Orchard networks are becoming increasingly central to the mathematical study of phylogenetic networks. The class of orchard networks contains the class of tree-child networks but, unlike tree-child networks, the total number of vertices of an orchard network is not bounded by the size of its leaf set. Cherry-picking sequences underlie the structure of orchard networks. Such sequences reduce orchard networks to a single vertex by iteratively applying one of two reductions to a pair of leaves. In this paper, we use cherry-picking sequences to investigate the display set of a rooted binary orchard network $\cN$, which is the set of all rooted binary phylogenetic trees on the same leaf set as~$\cN$ that are displayed by $\cN$. In the first part of the paper, we characterise those rooted binary phylogenetic trees that are displayed by $\cN$ in terms of a particular type of cherry-picking sequence. Despite the resulting equivalence, which offers an alternative approach to deciding if a given rooted binary phylogenetic tree is displayed by $\cN$, we then show that this decision problem, also known as {\sc Tree Containment}, is NP-complete for rooted binary orchard networks. In the second part, we use a notion of cherry-picking sequences based on generalised reticulated cherries to establish an algorithm that lists all elements in the display set of $\cN$. While the naive algorithm for this task has a running time that is exponential in the number of vertices in $\cN$ that have in-degree two, the running time of our algorithm is only exponential if the size of the display set of $\cN$ is exponential.
\end{abstract}

\maketitle

\section{Introduction}

In evolutionary biology, rooted phylogenetic networks have become increasingly popular in analysing the ancestral history of a set of taxa such as species, populations, and viruses (for a recent review, see~\cite{claudia26} and references therein). In contrast to rooted phylogenetic trees, rooted phylogenetic networks can represent non-treelike (reticulate) processes, including hybridisation, lateral gene transfer (LGT), and reassortment. To facilitate the development of accurate and efficient algorithms to reconstruct phylogenetic networks, a precise understanding of their mathematical and statistical properties is crucial. 

In the context of investigating and leveraging the combinatorial structure of rooted phylogenetic networks, rooted orchard networks continue to play an important role. The class of rooted orchard networks, which was formally introduced in~\cite{erdos19,janssen21}, generalises the well-studied class of rooted tree-child networks and, therefore, rooted normal networks, and has been shown to have several advantageous properties. Rooted orchard networks are defined to be exactly those rooted phylogenetic networks that can be reduced to a single leaf by repeatedly applying one of two reductions to a pair of leaves. The resulting sequence of reductions is referred to as a cherry-picking sequence (formal definition is given in the next section). Not only are cherry-picking sequences frequently used to establish mathematical results, they also provide approaches for some algorithmic problems that are related to the reconstruction of rooted orchard networks from rooted phylogenetic trees~\cite{bordewich26+}. In addition to the definition of rooted orchard networks in terms of cherry-picking sequences, two equivalent definitions have been established. First, it was shown that rooted orchard networks form exactly the class of rooted phylogenetic networks that admit a certain time-consistent vertex labelling (the class of LGT networks)~\cite{vaniersel22}. Second, these networks can also be characterised in terms of cherry covers, which are decompositions of the edge set of a rooted orchard network~\cite{vaniersel21}. Moreover, although rooted binary orchard networks have very few structural constraints and their number of vertices with in-degree at least two is not bounded by the number of leaves~\cite{erdos19}, they are encoded by their ancestral profiles and trinets~\cite{erdos19,semple21}. These results imply that no two rooted binary orchard networks have the same ancestral profile or the same set of trinets. 

Under the common assumption that individual genes evolve in a treelike way, rooted phylogenetic networks are  often viewed as directed graphs obtained from fusing several gene trees. Taking this viewpoint, a recurring task in reconstructing and analysing rooted phylogenetic networks is to decide if a rooted phylogenetic tree $\cT$ is displayed by (contained in) a given rooted phylogenetic network $\cN$ that has the same leaf set as $\cT$. This decision problem, known as {\sc Tree Containment}, is NP-complete for when $\cN$ is an arbitrary rooted binary phylogenetic network~\cite{kanj08} and polynomial-time solvable for certain subclasses of rooted binary phylogenetic networks, including tree-child, nearly stable, and reticulation-visible networks~\cite{bordewich16,gambette18, gunawan17,iersel10}. Curiously, the computational complexity of deciding {\sc Tree Containment} for rooted orchard networks has remained open. 

\begin{figure}
\center
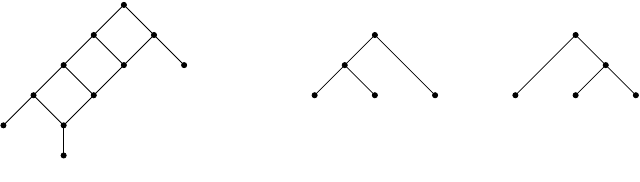
\caption{A rooted binary orchard network $\cN$ with three reticulations and $|D(\cN)|=2$, and the two rooted binary phylogenetic trees $\cT_1$ and $\cT_2$ displayed by $\cN$.}
\label{ladder}
\end{figure}

In this paper, we use cherry-picking sequences to investigate the display set $D(\cN)$ of a rooted binary orchard network $\cN$ on leaf set $X$, which is the set of all rooted binary phylogenetic trees on leaf set $X$ that  are displayed by $\cN$.  First, we characterise those rooted binary phylogenetic trees that are elements of $D(\cN)$ in terms of a particular type of cherry-picking sequence. Establishing this characterisation was motivated by a similar characterisation for rooted tree-child networks that  led to a linear-time algorithm to decide instances of {\sc Tree Containment} that consist of a rooted tree-child network and a rooted phylogenetic tree~\cite{janssen21}. Unfortunately our characterisation does not lead to  an analogous algorithm for rooted binary orchard networks. In fact, we show that {\sc Tree Containment} is NP-complete for rooted binary orchard networks. Despite this negative result, we then use a notion of cherry-picking sequences that applies to a pair of pendant subtrees rather than a pair of leaves to develop an algorithm, called {\sc List All Displayed Trees}, that lists all elements in $D(\cN)$. The size of $D(\cN)$ is bounded above by $2^k$, where $k$ is the number of vertices in $\cN$ with in-degree two, that is the number of reticulation vertices. Hence, the naive approach that lists the elements in $D(\cN)$ by considering all $2^k$ possibilities of choosing exactly one edge directed into each vertex of in-degree two and extending these choices to rooted subgraphs of $\cN$ which then, in turn, lead to the elements in $D(\cN)$ has an exponential running time regardless of $|D(\cN)|$. This is disadvantageous because, although the upper bound of $2^k$ is sharp, for example, for rooted binary normal networks, there exist rooted binary orchard networks whose display set is substantially smaller. For example, for all $k\ge 1$, there exists a rooted binary orchard network $\cN$ with three leaves and $k$ vertices with in-degree two such that $|D(\cN)|=2$. To illustrate, such an orchard network is shown in Figure~\ref{ladder} when $k=3$.
In contrast to the above-mentioned naive approach, the running time of {\sc List All Displayed Trees} is  $O\left(k\cdot {\rm poly}(|X|+k) + k\cdot |D(\cN)|^2\cdot {\rm poly}(|X|)\right)$. In particular, the running time of  {\sc List All Displayed Trees} is only exponential if the size of $D(\cN)$ is exponential.

The paper is organised as follows. The next section contains notation and terminology. In Sections~\ref{sec:characterise} and~\ref{sec:hard}, we characterise the rooted binary phylogenetic trees that  are displayed by a rooted binary orchard network and show that {\sc Tree Containment} is computationally hard for instances that consist of an arbitrary rooted binary orchard network and a rooted binary phylogenetic tree, respectively. Lastly, in Section~\ref{sec:list} we present the algorithm {\sc List All Displayed Trees} and establish its correctness and running time.

\section{Preliminaries}

This section gives definitions and terminology on phylogenetic trees and networks that are used in the following sections. Throughout the paper, $X$ denotes a non-empty finite set.

\noindent {\bf Phylogenetic networks and trees.} A {\it rooted binary phylogenetic network~$\cN$ on $X$} is a rooted acyclic digraph with no parallel edges that satisfies the following properties:
\begin{enumerate}[(i)]
\item the unique root has out-degree two,
\item a vertex of out-degree zero has in-degree one, and the set of vertices of out-degree zero is $X$, and
\item all other vertices have either in-degree one and out-degree two, or in-degree two and out-degree one.
\end{enumerate}
For technical reasons, if $|X|=1$, we allow $\cN$ to consist of the single vertex in~$X$. The set $X$ is the {\it leaf set} of $\cN$ and the vertices in $X$ are called {\it leaves}. A vertex of in-degree one and out-degree two is a {\em tree vertex}, whereas a vertex of in-degree two and out-degree one is a {\em reticulation}. Furthermore, the number of reticulations in $\cN$ is denoted by $r(\cN)$. Similar to the terminology for vertices of $\cN$, we refer to an edge that is directed into a reticulation as a {\em reticulation edge}.  A {\it rooted binary phylogenetic $X$-tree} is a phylogenetic network $\cN$ on $X$ with $r(\cN)=0$. Since all phylogenetic networks and trees are rooted and binary throughout this paper, we refer to a rooted binary phylogenetic network simply as a {\it phylogenetic network} and to a rooted binary phylogenetic tree as a {\it phylogenetic tree}.

Let $(u, v)$ be an edge in a phylogenetic network $\cN$ on $X$. Then $u$ is a {\it parent} of $v$, and $v$ is a {\it child} of $u$. Furthermore, for a leaf $\ell$ of $\cN$, we denote by $p_\ell$ the unique parent of $\ell$ in $\cN$. For two vertices $u'$ and $\ell$ in $\cN$ such that $\ell \in X$, we say that $\ell$ is a {\it leaf descendant} of $u'$ if there exists a directed path from $u'$ to $\ell$ in $\cN$. Note that each leaf of $\cN$ is a leaf descendant of itself. A subset $X'$ of $X$ is a {\em cluster} of $\cN$ if there is a vertex in $\cN$ whose set of leaf descendants is $X'$.

Next, let $\cN$ and $\cN'$ be two phylogenetic networks on $X$ with vertex sets~$V$ and $V'$, respectively. We say that $\cN$ and $\cN'$ are {\it isomorphic} if there exists a bijection $\phi: V\rightarrow V'$ with $\phi(\ell)=\ell$ for all $\ell\in X$ and $(u, v)$ is an edge in~$\cN$ if and only if $(\phi(u), \phi(v))$ is an edge in $\cN'$ for all $u, v\in V$. If $\cN$ and $\cN'$ are isomorphic, we write $\cN\cong \cN'$. 

\noindent {\bf Displaying.} Let $\cN$ be a phylogenetic network on $X$, and let $\cT$ be a phylogenetic $X'$-tree with $X'\subseteq X$. We say that $\cT$ is {\it displayed} by $\cN$ if there exists a subgraph of $\cN$ that is a subdivision of $\cT$. Furthermore, the {\it display set} of $\cN$ is the set of all phylogenetic $X$-trees that are displayed by $\cN$. We denote the display set of $\cN$ by $D(\cN)$. 

Viewing a phylogenetic network as an amalgamation of gene trees, a basic task is the resolution of the following decision problem, which was shown to be NP-complete by Kanj et al.~\cite{kanj08}.

\noindent {\sc Tree Containment} $(\cN,\cT)$\\
\noindent {\bf Instance.} A phylogenetic network $\cN$ on $X$ and a phylogenetic $X$-tree $\cT$.\\
\noindent {\bf Question.} Is $\cT$ displayed by $\cN$?

\noindent In this paper, we investigate the computational complexity of {\sc Tree Containment} $(\cN,\cT)$ for when $\cN$ is an orchard network.

\noindent {\bf Switchings.}
A concept that is closely related to the notion of displaying and used throughout the remainder of the paper is the following. Let $\cN$ be a phylogenetic network on $X$. A subset $\cS$ of the reticulation edges of $\cN$ is a {\it switching} of $\cN$ if, for each reticulation $v$ of $\cN$, the set $\cS$ contains precisely one of the two reticulation edges that are directed into $v$. Now, let $\cS$ be a switching of $\cN$. If we delete each reticulation edge in $\cN$ that is not in $\cS$, then the resulting directed graph $G$ contains no underlying cycle and, for each leaf $\ell\in X$, it is easily checked that there is a directed path from the root of $G$ to $\ell$. If we now take $G$ and repeatedly delete each vertex with out-degree zero that is not in $X$ and each vertex with in-degree zero and out-degree one until there are no such vertices, and then suppress each vertex with in-degree one and out-degree one, we obtain a phylogenetic $X$-tree $\cT$. We say that $\cS$ {\em yields} $\cT$. Note that $\cT$ is well defined and, by construction, $\cT$ is displayed by $\cN$. Conversely, observe that, if $\cT$ is a phylogenetic $X$-tree that is displayed by $\cN$, then there exists a switching that yields $\cT$. In summary, this leads to the following observation.

\begin{observation}
\label{o:switching}
Let $\cN$ be a phylogenetic network on $X$, and let $\cT$ be a phylogenetic $X$-tree. Then $\cT$ is displayed by $\cN$ if and only if there exists a switching of $\cN$ that yields $\cT$.
\end{observation}

\noindent {\bf Cherries and reticulated cherries.} 
Let $\cN$ be a phylogenetic network on~$X$, and let $x$ and $y$ be two distinct elements in $X$. If $p_x=p_y$, then $\{x, y\}$ is a {\it cherry} of $\cN$. Moreover, if $(p_y, p_x)$ is an edge in $\cN$ and $p_x$ is a reticulation, then $(x, y)$ is a {\it reticulated cherry} of $\cN$.

We next define two operations that reduce cherries and reticulated cherries in phylogenetic networks (and phylogenetic trees). Let $\cN$ be a phylogenetic network on~$X$ and let $x, y\in X$. First, suppose that $\{x, y\}$ is a cherry in $\cN$. Then {\it reducing $(x, y)$} is the operation of deleting $x$, and either suppressing~$p_x$ if it now has in-degree one and out-degree one or deleting $p_x$ if it is the root of $\cN$. Second, suppose that $(x, y)$ is a reticulated cherry in $\cN$. Then {\it reducing $(x, y)$} is the operation of deleting $(p_y, p_x)$ and suppressing $p_x$ and~$p_y$.

\noindent {\bf Cherry-picking sequences and orchard networks.} 
Let $\cN_0$ be a phylogenetic network on $X$, and let
$$\cN_0,\cN_1,\cN_2,\ldots,\cN_s$$
be a sequence of  phylogenetic networks such that, for each $i\in\{0,1, 2, \ldots, s-1\}$, the phylogenetic network $\cN_{i+1}$ is 
obtained from $\cN_{i}$ by reducing either a cherry or a reticulated cherry~$(x_{i+1}, y_{i+1})$, where $x_i$ and $y_i$ are two leaves in~$\cN_i$. Then
$$\sigma=(x_1, y_1), (x_2, y_2), \ldots, (x_s, y_s)$$
is called a {\it cherry-picking sequence} for $\cN_0$. Without explicitly referring to the networks $\cN_1,\cN_2,\ldots,\cN_{s-1}$, we also say that {\it applying} $\sigma$ to $\cN_0$ results in~$\cN_s$. Moreover, $\sigma$ is referred to as a {\it maximal} (resp.\ {\it complete}) cherry-picking sequence for $\cN_0$ if $\cN_s$ has no cherry or reticulated cherry (resp. if $\cN_s$ is the single vertex $y_s$). Observe that $s=(|X|-1)+r(\cN)$ if $\sigma$ is complete, since at each iteration we either delete a leaf or delete a reticulation edge. Lastly, if $\cN_0$ has a complete cherry-picking sequence, then $\cN_0$ is called an {\it orchard network}.

A consequence of the next lemma~\cite{erdos19, janssen21} is that if $\cN$ is an orchard network, then a complete cherry-picking sequence for $\cN$ can be obtained by repeatedly reducing an arbitrary cherry or reticulated cherry.

\begin{lemma}
Let $\cN$ be a phylogenetic network on $X$, and let $\cN'$ be a phylogenetic network obtained from $\cN$ by reducing either a cherry or a reticulated cherry. Then $\cN$ is orchard if and only if $\cN'$ is orchard.
\label{does-not-matter}
\end{lemma}

The class of orchard networks contains the well-studied class of tree-child networks~\cite[Lemma~4.1]{bor16a}. A phylogenetic network is {\em tree-child} if every non-leaf vertex has a child that is either a tree vertex or a leaf~\cite{car09}. It is worth noting that the number of reticulations of a tree-child network is (linearly) bounded by the size of its leaf set, whereas, for an orchard network, the number of reticulations is not bounded by the size of its leaf set~\cite{erdos19}.

\section{Characterising Containment via Cherry-Picking Sequences}
\label{sec:characterise}

In the context of tree-child networks on $X$, Janssen and Murakami established a characterisation that led to a linear-time algorithm for deciding if a phylogenetic $X$-tree $\cT$ is displayed by tree-child network $\cN$ on $X$~\cite[Theorem 5 and Algorithm 6]{janssen21}. Briefly, their characterisation shows that a  {\it complete tree-child cherry-picking sequence} for $\cN$ is also such a sequence for~$\cT$ if and only if $\cT$ is displayed by $\cN$. A complete tree-child cherry-picking sequence $(x_1, y_1), (x_2, y_2), \ldots, (x_s, y_s)$ is a complete cherry-picking sequence whose ordered pairs satisfy the property that, for each $i\in\{1,2,\ldots,s-1\}$, we have $x_i\notin\{y_{i+1},y_{i+2},\ldots,y_s\}$. The main result of this section (Theorem~\ref{t:leiden}) establishes a similar characterisation for orchard networks. However, unless $\text{P}=\text{NP}$, this characterisation cannot be used to develop a polynomial-time algorithm for solving instances of {\sc Tree Containment}~$(\cN,\cT)$ for when $\cN$ is an orchard network. We will show in the next section that this decision problem is NP-complete for such instances.

Towards stating Theorem~\ref{t:leiden}, we start by defining a particular type of cherry-picking sequence for phylogenetic trees which was first introduced in~\cite{bordewich26+}. Let $\cT_0$ be a phylogenetic $X'$-tree, and let $x$ be an element in $X'$. We denote by $\cT_0\backslash x$ the phylogenetic tree obtained from $\cT_0$ by deleting $x$, and either suppressing $p_x$ if it now has in-degree one and out-degree one or deleting $p_x$ if it is the root of $\cT_0$.  Now let
$$\sigma=(x_1, y_1), (x_2, y_2), \ldots, (x_s, y_s)$$
be a sequence of ordered pairs in $X\times X$, where $X'\subseteq X$. 
For each $i\in\{1,2,\ldots,s\}$, let $\cT_i$ be the phylogenetic tree obtained from $\cT_{i-1}$ in one of the following three ways:
\begin{enumerate}[(ORT$1$)]
\item If $\{x_i, y_i\}$ is not a cherry in $\cT_{i-1}$, then $\cT_i\cong\cT_{i-1}$.
\item If $\{x_i, y_i\}$ is a cherry in $\cT_{i-1}$, then $\cT_i$ is obtained from $\cT_{i-1}$ by reducing $(x_i, y_i)$.
\item If $\{x_i, y_i\}$ is a cherry  in $\cT_{i-1}$, then $\cT_i$ is a  phylogenetic tree such that $\cT_i\backslash x_i \cong \cT_{i-1}\backslash x_i$.
\end{enumerate}
\noindent Note that if $\{x_i, y_i\}$ is a cherry in $\cT_{i-1}$, then we can apply either (ORT$2$) or (ORT$3$). Also note that if $\{x_i, y_i\}$ is a cherry in $\cT_{i-1}$ and we apply (ORT$3$), then we can choose $\cT_i\cong \cT_{i-1}$. We call $\sigma$ an {\em orchard cherry-picking sequence} for $\cT_0$ if $\cT_s$ consists of the single vertex $y_{s}$.

\noindent {\bf Remarks.} First, Bordewich et al.~\cite{bordewich26+} introduced orchard cherry-picking sequences for collections of phylogenetic $X$-trees as opposed to a single phylogenetic tree. It is straightforward to check that their definition is equivalent to the definition given above when both are applied to collections of phylogenetic trees of size one and $X'=X$. Second, although every complete cherry-picking sequence for a phylogenetic tree is also an orchard cherry-picking sequence for the same tree, the converse is not necessarily true due to the allowance for (ORT$1$) and~(ORT$3$).

The main result of this section is the following theorem. Its proof is an immediate consequence of two lemmas, namely Lemmas~\ref{l:one} and~\ref{l:two}.

\begin{theorem}
\label{t:leiden}
Let $\cN$ be an orchard network on $X$, and let $\sigma$ be a complete cherry-picking sequence for $\cN$. Furthermore, let $\cT$ be a phylogenetic $X$-tree. Then $\cN$ displays $\cT$ if and only if $\sigma$ is an orchard cherry-picking sequence for $\cT$.
\end{theorem}

The first of the two lemmas is a special case of~\cite[Lemma 3.3]{bordewich26+}.
\begin{lemma}
\label{l:one}
Let $\cN$ be an orchard network on $X$, and let $\sigma$ be a complete cherry-picking sequence for $\cN$. Furthermore, let $\cT$ be a phylogenetic $X$-tree. If $\cN$ displays $\cT$, then $\sigma$ is an orchard cherry-picking sequence for $\cT$.
\end{lemma}

The second lemma establishes the converse of Lemma~\ref{l:one} by choosing $X'=X$ in its statement. 

\begin{lemma}
\label{l:two}
Let $\cN$ be an orchard network on $X$, and let $\sigma$ be a complete cherry-picking sequence for $\cN$. Furthermore, let $\cT$ be a phylogenetic $X'$-tree, where $X'\subseteq X$. If $\sigma$ is an orchard cherry-picking sequence for $\cT$, then $\cT$ is displayed by $\cN$.
\end{lemma}

\begin{proof}
Let $\sigma=(x_1, y_1), (x_2, y_2), \ldots, (x_s, y_s)$ be a complete cherry-picking sequence for $\cN$, and suppose that $\sigma$ is an orchard cherry-picking sequence for $\cT$. We use induction on the length of $\sigma$ to show that $\cN$ displays $\cT$. If $s=1$, then $X=\{x_1, y_1\}$. Since $X'\subseteq \{x_1, y_1\}$, it follows that either $\cT\cong \cN$ or $\cT$ consists of a single vertex labelled either $x_1$ or $y_1$. For all three possibilities, the sequence $\sigma=(x_1, y_1)$ is an orchard cherry-picking sequence for $\cT$ and $\cN$ displays $\cT$, so the lemma holds. Now assume that $s > 1$ and that the lemma holds for all orchard networks $\cN'$ and phylogenetic trees~$\cT'$, where the leaf set of $\cT'$ is a subset of the leaf set of $\cN'$, and $\cN'$ has a complete cherry-picking sequence of length $s-1$ that is also an orchard cherry-picking sequence for $\cT'$. We consider two cases.

First, assume that $(x_1,y_1)$ is the only ordered pair of $\sigma$ in which $x_1$ appears. Then, as $\sigma$ is complete, $\{x_1,y_1\}$ is a cherry in $\cN$. Thus $(x_2, y_2), (x_3, y_3), \ldots, (x_s, y_s)$ is a complete cherry-picking sequence for the orchard network $\cN_1$ on $X-\{x_1\}$ obtained from $\cN$ by reducing $(x_1,y_1)$. Depending on whether (ORT$1$), (ORT$2$), or (ORT$3$) is applied to $\cT$ relative to $(x_1, y_1)$, let $\cT_1$ denote the resulting phylogenetic tree. If $x_1\not\in X'$, then (ORT$1$) is applied and so $\cT_1\cong \cT$. Moreover, $(x_2, y_2), (x_3, y_3), \ldots, (x_s, y_s)$ is an orchard cherry-picking sequence for $\cT_1$. Therefore, by the induction assumption, $\cN_1$ displays $\cT_1$, and so $\cN$ displays $\cT$.  If $x_1\in X'$, then, as $(x_1, y_1)$ is the only ordered pair of $\sigma$ in which $x_1$ appears and $\sigma$ is an orchard cherry-picking sequence for $\cT$, it follows that $y_1\in X'$ and $\{x_1, y_1\}$ is a cherry in $\cT$. If $\cT_1$ is obtained from $\cT$ by applying (ORT$3$), then $\sigma$ contains another ordered pair in which $x_1$ appears, a contradiction. Therefore $\cT_1$ is obtained from $\cT$ by applying (ORT$2$). Thus $(x_2, y_2), (x_3, y_3), \ldots, (x_s, y_s)$ is an orchard cherry-picking sequence for $\cT_1$, and so, by the induction assumption, $\cN_1$ displays $\cT_1$. Since each of $\cN$ and $\cT$ has cherry $\{x_1,y_1\}$, it follows that $\cN$ displays $\cT$.

Second, assume that $(x_1,y_1)$ is not the only ordered pair of $\sigma$ in which~$x_1$ appears. Then $(x_1,y_1)$ is a reticulated cherry in $\cN$ and $(x_2, y_2), (x_3, y_3), \ldots, (x_s, y_s)$ is a complete cherry-picking sequence for the orchard network $\cN_1$ on $X$ obtained from $\cN$ by reducing $(x_1,y_1)$. Let $e=(p_{y_1}, p_{x_1})$. Depending on whether (ORT$1$), (ORT$2$), or (ORT$3$) is applied to $\cT$ relative to $(x_1, y_1)$, let $\cT_1$ denote the resulting phylogenetic tree. If $\cT_1$ is obtained from $\cT$ by applying (ORT$1$), then $\{x_1, y_1\}$ is not a cherry in $\cT$, and so $\cT_1\cong \cT$ and $(x_2, y_2), (x_3, y_3), \ldots, (x_s, y_s)$ is an orchard cherry-picking sequence for $\cT_1$. It now follows by the induction assumption that $\cN_1$ displays $\cT_1$, and so $\cN$ displays $\cT$. If $\cT_1$ is obtained from $\cT$ by applying (ORT$2$), then $\{x_1, y_1\}$ is a cherry in $\cT$, and so $\cT_1\cong \cT\backslash x_1$. Since $(x_2, y_2), (x_3, y_3), \ldots, (x_s, y_s)$ is an orchard cherry-picking sequence for $\cT\backslash x_1$, and therefore for $\cT_1$, it follows that $\cN_1$ displays $\cT_1$. Therefore there is a subgraph of $\cN_1$ that is a subdivision of $\cT_1$. Since $\{x_1, y_1\}$ is a cherry of $\cT$, we deduce that there is a subgraph of $\cN$ that is a subdivision of $\cT$ using $e$ and $(p_{x_1}, x_1)$. Thus $\cN$ displays $\cT$. Lastly, if $\cT_1$ is obtained from $\cT$ by applying (ORT$3$), then $\{x_1, y_1\}$ is a cherry in $\cT$ and $\cT_1\backslash x_1\cong \cT\backslash x_1$. As $(x_2, y_2), (x_3, y_3), \ldots, (x_s, y_s)$ is an orchard cherry-picking sequence for $\cT_1$, it follows that $\cN_1$ displays $\cT_1$, and therefore $\cN_1$ displays $\cT_1\backslash x_1$. In turn, as $\{x_1, y_1\}$ is a cherry of $\cT$, this implies that there is a subgraph of $\cN$ that is a subdivision of $\cT$ using $e$, and so $\cN$ displays $\cT$. This completes the proof of the lemma.
\end{proof}

Theorem~\ref{t:leiden} immediately follows by combining Lemmas~\ref{l:one} and~\ref{l:two}.

\begin{figure}[t]
\centering
\scalebox{1.05}{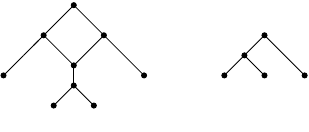}
\caption{An orchard network $\cN$ on $X=\{1,2,3,4\}$, a complete cherry-picking sequence $\sigma=(2,3),(3,1),(3,4)(1,4)$ for $\cN$, and a phylogenetic $X'$-tree with $X'=\{1,2,4\}$ and $X'\subset X$. Although $\cT$ is displayed by $\cN$, the sequence $\sigma$ is not an orchard cherry-picking sequence for $\cT$.}
\label{fig:subset}
\end{figure}

\noindent {\bf Remark.} The statement of Lemma~\ref{l:one} does not hold if we replace $\cT$ with a phylogenetic $X'$-tree, where $X'\subseteq X$. The reason for this is that if $\{x, y\}$ is a cherry of an orchard network $\cN$, and $x\in X'$ and $y\not\in X'$, then $\cN$ could display $\cT$ but a complete cherry-picking sequence for $\cN$ that contains $(x, y)$ is not an orchard cherry-picking sequence for $\cT$. An example is illustrated in Figure~\ref{fig:subset}.

\section{{\sc Tree Containment} for Orchard Networks}
\label{sec:hard}
In this section, we show that deciding if a phylogenetic tree is displayed by an orchard network is NP-complete. More specifically, we establish the following theorem.

\begin{theorem}
\label{t:hard}
Let $\cN$ be an orchard network on $X$, and let $\cT$ be a phylogenetic $X$-tree. Solving {\sc  Tree Containment} $(\cN,\cT)$ is {\em NP}-complete.
\end{theorem}

\begin{proof}
Let $\cS$ be a switching of $\cN$, and let $\cT'$ be the phylogenetic $X$-tree that $\cS$ yields. It can be checked in polynomial time if $\cT'\cong\cT$. Thus, it follows by Observation~\ref{o:switching} that {\sc Tree Containment} $(\cN,\cT)$ is in NP.

We next establish a polynomial-time reduction from {\sc Tree Containment} $(\cN',\cT')$ for when $\cN'$ is an arbitrary phylogenetic network on $X'$, and  $\cT'$ is a  phylogenetic $X'$-tree. Let $k=r(\cN')$, and let $\{v_1,v_2,\ldots,v_k\}$ be the set of reticulations in $\cN'$. We construct an orchard network $\cN$ on $X$ from $\cN'$ with $2k$~reticulations and $|X|=|X'|+2k$, and a phylogenetic $X$-tree $\cT$ from $\cT'$ such that $\cN$ displays $\cT$ if and only if $\cN'$ displays $\cT'$. The construction of $\cN$ and $\cT$ from $\cN'$ and $\cT'$, respectively, is illustrated in Figure~\ref{fig:reduction}. We note that the construction has a flavour that is similar to that used in the proof of Theorem 3 of van Iersel et al.~\cite{iersel10}.

\begin{figure}[t]
\centering
\scalebox{1.05}{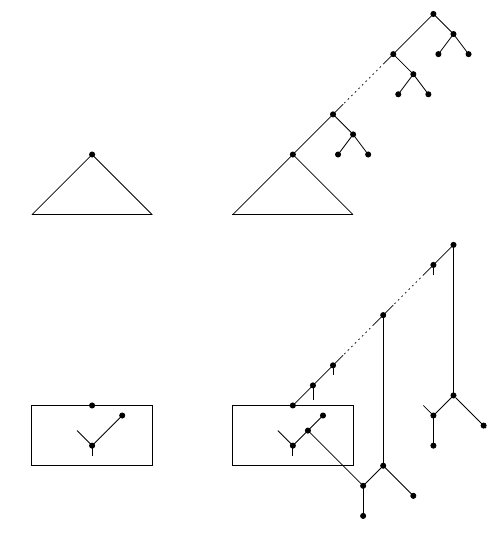}
\caption{Construction of $\cN$ and $\cT$ from $\cN'$ and $\cT'$, respectively, as described in the proof of Theorem~\ref{t:hard} with $r(\cN')=k$.}
\label{fig:reduction}
\end{figure}

To begin the formal description of the construction, let
$$\big\{u_1,u_2,\ldots,u_k,w_1,w_2,\ldots,w_k, \ell_1,\ell_1',\ell_2,\ell_2',\ldots,\ell_k,\ell_k'\big\}$$
be a set of new vertices such that $X'\cap\{\ell_1,\ell_1',\ell_2,\ell_2',\ldots,\ell_k,\ell_k'\}=\emptyset$. Obtain~$\cT$ from $\cT'$ by adding the new edges in the union of
$$\left\{(u_1,u_2),(u_2,u_3),\ldots,(u_k,\rho_{\cT'})\right\}$$
and
\begin{equation*}
\bigcup_{i=1}^k \left \{(u_i,w_i),(w_i,\ell_i),(w_i,\ell_i')\right\},
\end{equation*}
where $\rho_{\cT'}$ is the root of $\cT'$. Intuitively, for each $v_i$ in $\cN'$ with $i\in\{1,2,\ldots,k\}$, there exists a cherry in $\cT$. Observe that the root of~$\cT$ is~$u_1$. Turning to the construction of $\cN$, let
\begin{align*}
\big\{s_1, s_2, \ldots, s_k, t_1, t_2, \ldots, t_k, v'_1, v'_2, \ldots, v'_k, & q_1, q_2, \ldots, q_k\big\} \\
& \cup \left\{\ell_1,\ell_1',\ell_2,\ell_2',\ldots,\ell_k,\ell_k'\right\}
\end{align*}
be a set of new vertices, and for each $i\in\{1,2,\ldots,k\}$, let $p_i$ be a parent of $v_i$ in $\cN'$. Obtain $\cN$ from $\cN'$ by first subdividing $(p_i,v_i)$ with $s_i$ and, second, adding the new edges in the union of
$$\left\{(q_1,q_2,),(q_2,q_3),\ldots,(q_k,\rho_{\cN'})\right\}$$
and
$$\bigcup_{i=1}^k \left\{(s_i, v_i'), (v_i', \ell_i), (q_i, t_i), (t_i, v_i'), (t_i, \ell_i')\right\}$$
where $\rho_{\cN'}$ is the root of $\cN'$. Intuitively, for each $v_i$ in $\cN'$ with $i\in\{1,2,\ldots,k\}$, there exists a reticulation $v_i'$ in $\cN$ such that $(\ell_i,\ell_i')$ is a reticulated cherry. This completes the construction of $\cN$ and $\cT$ and this construction takes time that is linear in $k$.

\begin{sublemma}
$\cN$ is orchard.
\label{sub1}
\end{sublemma}

\begin{proof}
Towards a contradiction, assume that $\cN$ is not orchard. Let $\sigma$ be a maximal cherry-picking sequence for $\cN$. Since $\cN$ is not orchard, $\sigma$ is not complete. Let $\cN''$ be the phylogenetic network that results from applying~$\sigma$ to $\cN$. By assumption, $\cN''$ is not a single vertex, and has no cherry or reticulated cherry. Let $P$ be a directed path from the root of $\cN''$ to a leaf $\ell$ such that $P$ is of maximum length. Let $p$ be the parent of $\ell$ in $\cN''$. If $p$ is the root of $\cN$ or a tree vertex, then either $\ell$ is a leaf of a cherry or there exists a directed path from the root of $\cN''$ to a leaf $\ell'$ with $\ell'\ne\ell$ that is longer than $P$; a contradiction. We may therefore assume that $p$ is a reticulation. Since $(\ell_i,\ell_i')$ is a reticulated cherry for all $i\in\{1,2,\ldots,k\}$ in $\cN$, it follows that $p=v_i$ for some $i\in\{1,2,\ldots,k\}$. If $v_i'$ is not a reticulation in~$\cN''$, then $(\ell,\ell_i)$ is a reticulated cherry in $\cN''$. On the other hand, if  $v_i'$ is a reticulation in $\cN''$, then $(\ell_i,\ell_i')$ is a reticulated cherry in $\cN''$. Both cases contradict the maximality of $\sigma$. It follows that $\cN$ is orchard. 
\end{proof}

\noindent It follows by (\ref{sub1}) that $(\cN,\cT)$ is an instance of {\sc Tree Containment} such that $\cN$ is orchard.

\begin{sublemma}
$\cT$ is displayed by $\cN$ if and only if $\cT'$ is displayed by $\cN'$.
\label{sub2}
\end{sublemma}

\begin{proof}
First, suppose that $\cT$ is displayed by $\cN$. Let $\cS$ be a switching of~$\cN$ that yields $\cT$. By construction of $\cT$ from $\cT'$, it follows that $\cS$ contains each reticulation edge $(t_i,v_i')$ with $i\in\{1,2,\ldots,k\}$. Now let $\cS'$ be the set of edges obtained from $\cS$ by deleting the edges $(t_1,v_1'),(t_2,v_2'),\ldots,(t_k,v_k')$ and, for each $i\in\{1,2,\ldots,k\}$ such that $(s_i,v_i)\in \cS$, replacing the edge $(s_i,v_i)$ with~$(p_i,v_i)$. Since $\cS$ yields $\cT$, a straightforward check now shows that $\cS'$ is a switching of $\cN'$ that yields $\cT'$. 

Second, suppose that $\cT'$ is displayed by $\cN'$. Let $\cS'$ be a switching of $\cN'$ that yields $\cT'$. Reversing the construction of $\cS'$ from $\cS$ as described in the previous paragraph, obtain a set $\cS$ of reticulation edges in $\cN$ from $\cS'$ by adding the edges $(t_1,v_1'),(t_2,v_2'),\ldots,(t_k,v_k')$ and, for each $i\in\{1,2,\ldots,k\}$ such that $(p_i,v_i)\in \cS'$, replacing the edge $(p_i,v_i)$ with $(s_i,v_i)$. Since $\cS'$ yields~$\cT'$, it follows that $\cS$ is a switching of $\cN$ that yields $\cT$. 
\end{proof}

(\ref{sub2}) completes the proof of the theorem.
\end{proof}

\section{Listing All Trees Displayed by an Orchard Network}\label{sec:list}

In this section, we establish the algorithm {\sc List All Displayed Trees} that returns the display set of an orchard network. The algorithm uses cherry-picking sequences based on generalised reticulated cherries. We describe these sequences next.

\begin{figure}[t]
\centering
\scalebox{1.055}{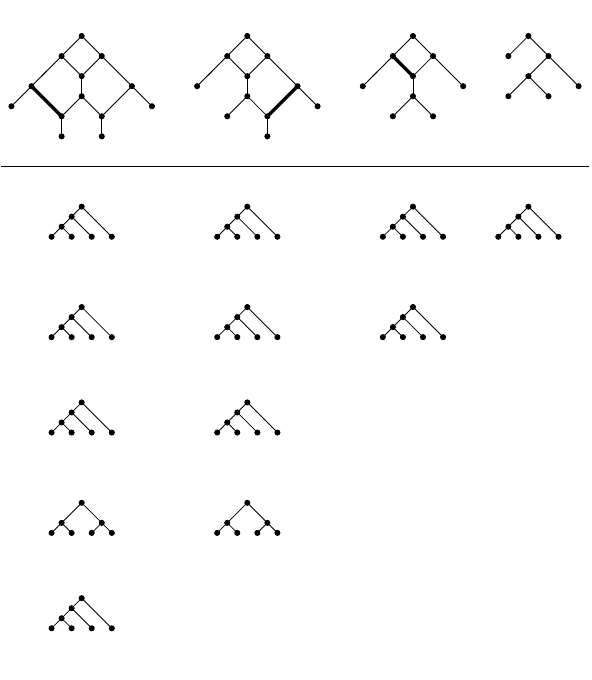}
\caption{Top: An orchard network $\cN_0$ and the sequence of networks $\cN_0$, $\cN_1$, $\cN_2$, $\cN_3$ with respect to the generalised reticulated cherry sequence $\Sigma=(\{2\},\{1\}),(\{3\},\{4\}),(\{2,3\},\{1\})$ for $\cN_0$. For each $i\in\{0,1,2\}$, the orchard network $\cN_{i+1}$ is obtained from $\cN_i$ by deleting the reticulation edge indicated by the thick line.  Bottom: The sets $D_3=\{\cT_1\}$, $D_2=\{\cT_1,\cT_2\}$, $D_1=\{\cT_1,\cT_2,\cT_3,\cT_4\}$, and $D_0=\{\cT_1,\cT_2,\ldots,\cT_5\}$ of trees that  Lines~\ref{line:skeleton}--\ref{line:for2-end} of the algorithm {\sc List All Displayed Trees} generate when applied to $\cN_0$ and $\Sigma$. Here $\cT_1$ is the skeleton tree of $\cN_0$ with respect to $\Sigma$, the tree $\cT_2$ is obtained by applying $(\{2,3\},\{1\})$ to $\cT_1$, the tree $\cT_3$ is obtained by applying $(\{3\},\{4\})$ to $\cT_1$, the tree $\cT_4$ is obtained by applying $(\{3\},\{4\})$ to $\cT_2$, and $\cT_5$ is obtained by applying $(\{2\},\{1\})$ to $\cT_2$. For each $i\in\{0,1,2,3\}$, observe that $D_i=D(\cN_i)$.}
\label{fig:alg}
\end{figure}

A subtree of a phylogenetic network $\cN$ is {\em pendant} if it can be obtained from $\cN$ by deleting a single edge, say $(u, w)$, in which case $u$ is the {\em parent} of the subtree which has root $w$. Let $\cN_0$ be an orchard network on $X$ with $k$ reticulations, and let $X_1$ and $Y_1$ be two disjoint subsets of $X$. We refer to $(X_1,Y_1)$ as a {\it generalised reticulated cherry} of $\cN_0$ if $\cN_0$ has two pendant subtrees with leaf sets $X_1$ and $Y_1$ and parents $v$ and $u$, respectively, where $(u, v)$ is a reticulation edge.
Observe that an (ordinary) reticulated cherry is a generalised reticulated cherry in which each pendant subtree consists of a single leaf. For the remainder of this paragraph, assume that  $(X_1,Y_1)$ is a generalised reticulated cherry of $\cN_0$. Let $\cN_1$ be the phylogenetic network on $X$ that is obtained from $\cN$ by deleting $(u,v)$ and suppressing the two resulting degree-two vertices. We say that $\cN_1$ has been obtained from $\cN_0$ by {\it reducing} $(X_1,Y_1)$. Since $\cN_0$ is orchard, it immediately follows by Lemma~\ref{does-not-matter} that $\cN_1$ is an
orchard network. Thus, by repeating the process of reducing a generalised reticulated cherry, we obtain a sequence
$$\cN_0,\cN_1,\cN_2,\ldots,\cN_k$$
of orchard networks on $X$ such that, for each $i\in\{1,2,\ldots,k\}$, the orchard network $\cN_i$ is obtained from $\cN_{i-1}$ by reducing a generalised reticulated cherry $(X_i,Y_i)$. We refer to
$$\Sigma=(X_1,Y_1),(X_2,Y_2),\ldots,(X_k,Y_k)$$
as a {\it generalised reticulated cherry sequence} for $\cN_0$. Loosely speaking, we can obtained a generalised reticulated cherry sequence for $\cN_0$ by taking a complete cherry-picking sequence for $\cN_0$ and ignoring those ordered pairs in the sequence corresponding to reducing a cherry. Observe that $\cN_k$ is a phylogenetic $X$-tree. We refer to $\cN_k$ as the {\it skeleton tree} of $\cN_0$ with respect to~$\Sigma$ and refer to $\cN_0,\cN_1,\cN_2,\ldots,\cN_k$ as the {\it sequence of networks} with respect to~$\Sigma$. An example of a generalised reticulated cherry sequence $\Sigma$ for an orchard network, together with the associated sequence of networks with respect to $\Sigma$, is shown in the top of Figure~\ref{fig:alg}.

The pseudocode of the algorithm {\sc List All Displayed Trees} is presented in Algorithm~\ref{alg:list}. It takes as input an orchard network and returns its display set. The algorithm makes use of the following terminology. Let $\cT$ be a phylogenetic $X$-tree, and let $\cS$ and $\cS'$ be two pendant subtrees of $\cT$ with disjoint leaf sets $X'$ and $Y'$, respectively. Let $w$ and $w'$ denote the roots, and $u$ and $u'$ denote the parents of $\cS$ and $\cS'$, respectively. Obtain a phylogenetic $X$-tree $\cT'$ from $\cT$ by deleting $(u, w)$, suppressing $u$ if it now has degree two or deleting $u$ if it now has degree one, subdividing $(u',w')$ with a new vertex~$v'$, and adding a new edge $(v',w)$.
We say that $\cT'$ is obtained from $\cT$ by {\it applying} $(X',Y')$.

\begin{algorithm}
\caption{{\sc List All Displayed Trees}}\label{alg:list}
\KwData{An orchard network $\cN_0$ on $X$.}
\KwResult{The display set of $\cN_0$.}
$k\gets\text{number of reticulations of }\cN_0$\;
\For{$i\leftarrow 1$ \KwTo $k$}{
\label{line:for-start}
$(X_i,Y_i)\gets\text{a generalised reticulated cherry of }\cN_{i-1}$\;
\label{cherry}
$\cN_i\gets\text{network obtained from }\cN_{i-1}\text{ by reducing }(X_i,Y_i)$\;
\label{line:for-end}
}
$D_{k}\gets\{\cN_k\}$\;
\label{line:skeleton}
\For{$i\leftarrow k-1$ \KwTo $0$}{
\label{line:for2-start}
$D_i\gets D_{i+1}$\; 
\label{line:copy}
\ForEach{$\cT'\in D_{i+1}$}{
$\cT''\gets\text{apply } (X_{i+1},Y_{i+1}) \text{ to } \cT'$\;
\label{line:move}
\If{$\cT''\notin D_i$}
    {
    \label{line:if-start}
        $D_i\gets D_i\cup\{\cT''\}$\;
    }
}
\label{line:for2-end}
}
 \KwRet{$D_0$}
 \label{line:return}
\end{algorithm}

\noindent Figure~\ref{fig:alg} illustrates the algorithm {\sc List All Displayed Trees} for when it is applied to the orchard network $\cN_0$ which has three reticulations and is shown in the top-left of this figure. First, Lines~\ref{line:for-start}--\ref{line:for-end} of the algorithm compute a generalised reticulated cherry sequence $\Sigma$ for $\cN_0$, say $$\Sigma=(X_1,Y_1),(X_2,Y_2),(X_3,Y_3)=(\{2\},\{1\}),(\{3\},\{4\}),(\{2,3\},\{1\}),$$ and the skeleton tree $\cN_3$ of $\cN_0$ with respect to $\Sigma$. Second  Lines~\ref{line:skeleton}--\ref{line:for2-end} of the algorithm compute, in order, the sets $D_3$, $D_2$, $D_1$, and $D_0$ of phylogenetic trees (see caption of Figure~\ref{fig:alg} for more details on these sets). Briefly, for each $i\in\{0,1,2\}$, the set $D_i$ is obtained by taking the union of $D_{i+1}$ and the set of all phylogenetic trees that can be obtained from an element in $D_{i+1}$ by applying $(X_{i+1}, Y_{i+1})$. We next establish that, in general, 
$D_0$ is the display set of~$\cN_0$.

\begin{theorem}
\label{t:alg-display-set}
Let $\cN_0$ be an orchard network on $X$, and let $k$ be the number of reticulations of $\cN_0$. Applied to $\cN_0$, the algorithm {\sc List All Displayed Trees} returns the display set of $\cN_0$. Furthermore, it takes time $O\left(k\cdot {\rm poly}(|X|+k)\right)$ to find a generalised reticulated cherry sequence for $\cN_0$ and the skeleton tree of $\cN_0$ with respect to that sequence. Moreover, given a generalised reticulated cherry sequence $\Sigma$ for $\cN_0$ and the skeleton tree of $\cN_0$ with respect to~$\Sigma$, it takes time $O\left(k\cdot |D(\cN_0)|^2\cdot {\rm poly}(|X|)\right)$ to return the display set of $\cN_0$.
\end{theorem}

\begin{proof}
Throughout the proof, we use the same terminology as in the pseudocode of {\sc List All Displayed Trees}. The first for-loop of the algorithm (Lines~\ref{line:for-start}--\ref{line:for-end}) computes a generalised reticulated cherry sequence $$\Sigma=(X_1,Y_1),(X_2,Y_2),\ldots,(X_k,Y_k)$$ for $\cN_0$ and the sequence of networks $\cN_0,\cN_1,\cN_2,\ldots,\cN_k$  with respect to $\Sigma$. Moreover, Line~\ref{line:skeleton} sets $D_k$ to be the set whose only element is the skeleton tree of $\cN_0$ with respect to $\Sigma$. 

We next turn to the second for-loop of the algorithm (Lines~\ref{line:for2-start}--\ref{line:for2-end}) and show that the set $D_0$ returned by {\sc List All Displayed Trees} is the display set of $\cN_0$. To establish this result, we  prove that $D_0\subseteq D(\cN_0)$ and $D(\cN_0)\subseteq D_0$. Let $(u_1,v)$ be the reticulation edge of $\cN_0$ that is deleted in obtaining $\cN_1$ from~$\cN_0$, and let $(u_2,v)$ be the other reticulation edge of $\cN_0$ that is directed into~$v$.  We start by using induction on $k$ to show that the $D_0\subseteq D(\cN_0)$ holds. If $k=0$, then $D_0=\{\cN_0\}$ and so the result holds. Now assume that $k\geq 1$ and that {\sc List All Displayed Trees} applied to an orchard network $\cN$ returns a set $D$ such that $D\subseteq D(\cN)$ whenever $\cN$ has at most $k-1$ reticulations. It immediately follows by the induction assumption that applying {\sc List All Displayed Trees} to~$\cN_1$ returns a set $D_1$ such that $D_1\subseteq D(\cN_1)$. 
Now, let $\cT''$ be an element of $D_0$. First, assume that~$\cT''$ is an element of~$D_1$. Then $\cT''\in D(\cN_1)$. Furthermore, since every  phylogenetic $X$-tree that is displayed by $\cN_1$ is also displayed by $\cN_0$, we have $\cT''\in D(\cN_0)$. Second, assume that $\cT''\notin D_1$. Hence $\cT''$ is obtained by applying $(X_1,Y_1)$ to some phylogenetic $X$-tree $\cT'$ in $D_1$ in Line~\ref{line:move} of the algorithm. Again, by induction, $\cT'\in D(\cN_1)$. Thus $\cT'$ is also displayed $\cN_0$. Let $\cS$ be a switching of  $\cN_0$ that yields $\cT'$. Since there also exists a switching of $\cN_1$ that yields $\cT'$, we may assume that $\cS$ contains $(u_2,v)$. Furthermore, by the construction of $\cT''$ from $\cT'$, the union $X_1\cup Y_1$ is a cluster of $\cT''$. It now follows that
$$\left(\cS-\{(u_2,v)\}\right)\cup\{(u_1,v)\}$$
is a switching of $\cN_0$ that yields $\cT''$. Hence $D_0\subseteq D(\cN_0)$.

To complete this part of the proof, we again use induction on $k$ to show that $D(\cN_0)\subseteq D_0$. If $k=0$, then  $D(\cN_0)=\{\cN_0\}$ and the algorithm returns $D_0=\{\cN_0\}$. Thus the result holds. Now assume that $k\geq 1$ and that {\sc List All Display Trees} applied to an orchard network $\cN$ returns a set $D$ such that $D(\cN)\subseteq D$ whenever $\cN$ has at most $k-1$ reticulations. Since $\cN_1$ has $k-1$ reticulations, it follows by the induction assumption that applying {\sc List All Displayed Trees} to $\cN_1$ returns a set $D_1$ such that $D(\cN_1)\subseteq D_1$. Now, let $\cT''$ be an element of $D(\cN_0)$.  First, assume that $\cT''$ is an element of $D(\cN_1)$. By induction, $\cT''\in D_1$. Moreover, by Line~\ref{line:copy} of {\sc List All Displayed Trees}, every tree in $D_1$ is also contained in $D_0$, and so $\cT''\in D_0$. Second assume that $\cT''$ is not an element of $D(\cN_1)$. Let $\cS$ be a switching of $\cN_0$ that yields $\cT''$. By Observation~\ref{o:switching}, $\cS$ exists. Since  $\cT''\notin D(\cN_1)$, it follows that $(u_1,v)\in\cS$ and, in particular, $X_1\cup Y_1$ is a cluster of $\cT''$. Consider the switching
$$\cS'=\left(\cS-\{(u_1,v)\}\right)\cup\{(u_2,v)\}$$
of $\cN_0$. Let $\cT'$ be the tree that $\cS'$ yields. By construction of $\cN_1$ from $\cN_0$, we have $\cT'\in D(\cN_1)$ and, by induction, $\cT'\in D_1$. 
Moreover, as $X_1\cup Y_1$ is a cluster of $\cT''$ and $(u_1,v)\notin\cS'$, the tree $\cT'$ has clusters $X_1$ and $Y_1$. It now follows that $\cT''$ is obtained by applying $(X_1,Y_1)$ to $\cT'$ in Line~\ref{line:move} of the algorithm, and so $\cT''\in D_0$. Hence $D(\cN_0)\subseteq D_0$. As we have shown that  $D_0\subseteq D(\cN_0)$ and $D(\cN_0)\subseteq D_0$, it now follows that {\sc List All Displayed Trees} returns the display set of $\cN_0$.

Since $\cN_0$ is binary, the total number of vertices of $\cN_0$ is $2(|X|+k)-1$~\cite[Lemma 2.1]{mcd15}. Thus to find a generalised reticulated cherry (Line~\ref{cherry}) by traversing $\cN_0$ takes time $O\left({\rm poly}(|X|+k)\right)$. As we iterate this process $k$ times, it takes time $O\left(k\cdot {\rm poly}(|X|+k)\right)$ to find a generalised reticulate cherry sequence for $\cN_0$ and the skeleton tree of $\cN_0$ with respect to that sequence. Now, let $\Sigma=(X_1,Y_1),(X_2,Y_2),\ldots,(X_k,Y_k)$ be a generalised reticulated cherry sequence for $\cN_0$, and let $\cN_k$ be the skeleton tree of $\cN_0$ with respect to~$\Sigma$. To see that it takes time $O\left(k\cdot |D(\cN_0)|^2\cdot {\rm poly}(|X|)\right)$ to return $D(\cN_0)$, we analyse the running times of Lines~\ref{line:skeleton}--\ref{line:return} of the algorithm {\sc List All Displayed Trees}. Observe that Line~\ref{line:move} takes time $O(\text{poly}(|X|))$ and Lines~\ref{line:if-start} and~\ref{line:for2-end}
take time $O(|D(\cN_0)|)$. As we iterate $k$ times through the outer for-loop and $|D(\cN_0)|$ times through the inner foreach-loop it now follows that  Lines~\ref{line:skeleton}--\ref{line:return} take time $O\left(k\cdot |D(\cN_0)|^2\cdot\text{poly}(|X|)\right)$ as claimed. This completes the proof of the theorem.
\end{proof}

\noindent{\bf Acknowledgments.} We thank Yukihiro Murakami for asking a question that led to Theorem~\ref{t:leiden}.

\end{document}